\documentclass[%
 reprint,
superscriptaddress,
 amsmath,amssymb,
 aps,
 prx,
]{revtex4-2}
\PassOptionsToPackage{hyphens}{url}
\usepackage[colorlinks=true,allcolors=black]{hyperref}
\usepackage{xurl}
\usepackage{amsmath,amssymb,amsfonts,bm}
\usepackage{graphicx}
\usepackage{booktabs}
\usepackage{braket}
\usepackage{mathtools}
\usepackage{array}
\usepackage{xcolor}

\begin{document}

\title{Quantum Memory beyond Classical Bounds for Long-Context Language Models}

\author{Maida Wang}
\affiliation{Centre for Computational Science, University College London, London, UK}

\author{Xiao Xue}
\affiliation{Centre for Computational Science, University College London, London, UK}

\author{Minh Chung}
\affiliation{Leibniz Supercomputing Centre of the Bavarian Academy of Sciences and Humanities, Boltzmannstrasse 1, 85748 Garching, Germany}
\author{Tobias Guggemos}
\affiliation{Leibniz Supercomputing Centre of the Bavarian Academy of Sciences and Humanities, Boltzmannstrasse 1, 85748 Garching, Germany}
\author{Peter V. Coveney}
\email[Contact author: ]{p.v.coveney@ucl.ac.uk}
\affiliation{Centre for Computational Science, University College London, London, UK}
\affiliation{Centre for Advanced Research Computing, \mbox{University College London, UK}}

\begin{abstract}
How language models retain an ever growing context within limited memory is a major challenge in long-context tasks. This paper explores the potential of quantum memory as a contextual resource for language models, specifically by encoding relational information from history into quantum states, with the retrieval method determined by subsequent queries. In a controlled long-context relational task, we rigorously establish an upper bound on accuracy achievable by any classical memory given a fixed capacity and surpass this limit on the Quantinuum System Model H2 trapped-ion processor. When storing relationships among 64 and 128 people, the single shot accuracy was 0.965 and 0.882, respectively, higher than that of any classical memory of the same scale. Frozen language models can turn this quantum readout directly into natural language answers. Scaling further to 12 qubits, we stored context comprising over 100,000 tokens. With error correction, a history of a few million tokens would fit in a few dozen logical qubits. This demonstration provides verifiable experimental evidence for context specific quantum memory and offers a new starting point for future memory architectures in language models that integrate quantum and classical systems.
\end{abstract}

\maketitle

\begin{figure*}[t]
\centering
\includegraphics[width=0.92\textwidth]{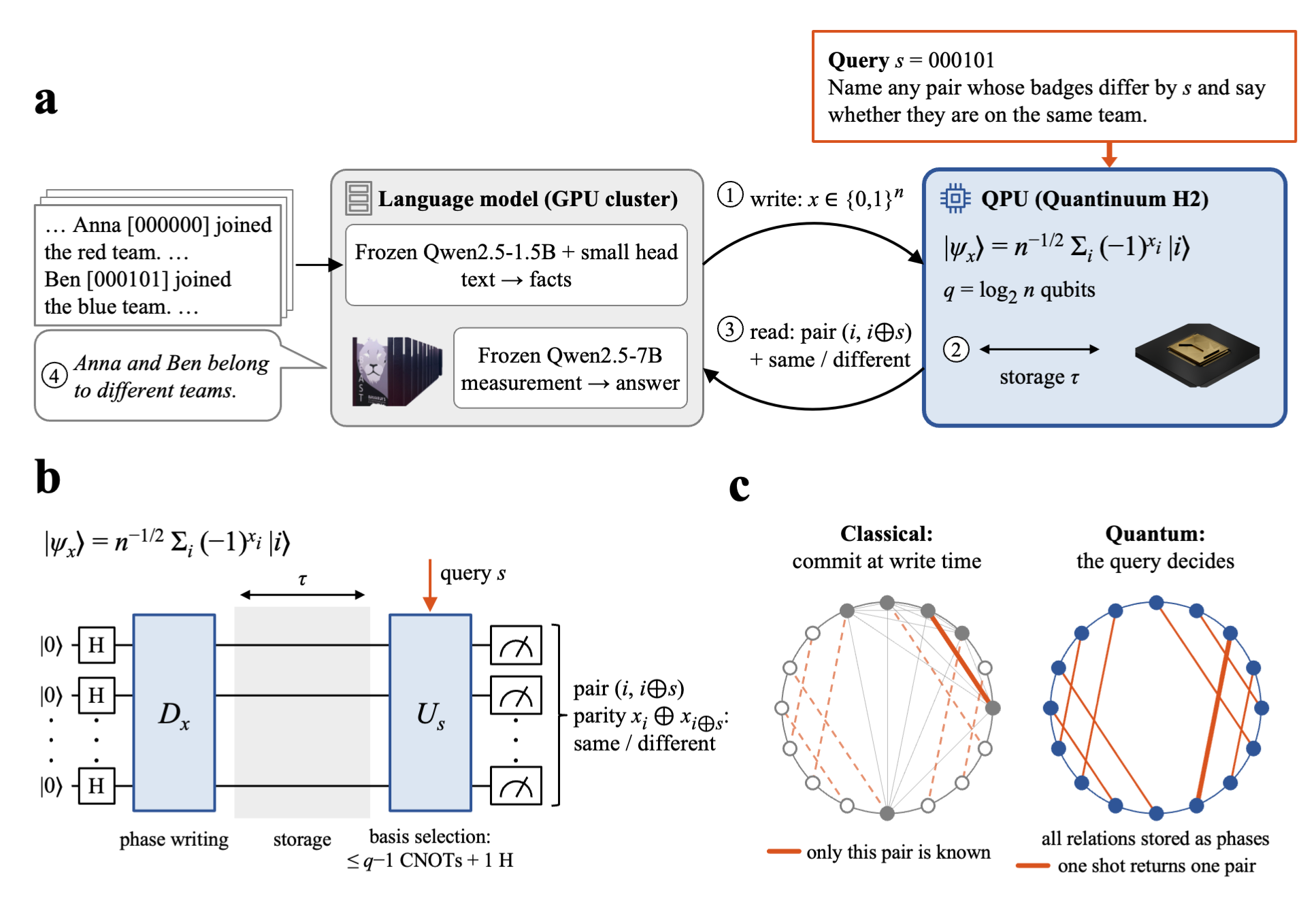}
\caption{Quantum memory for a language model. (a)~Hybrid loop. Facts extracted from the history on a GPU cluster are written into $q=\log_2 n$ qubits on Quantinuum H2-2 (1) and stored for a time $\tau$ (2). A later query $s$ selects the readout, which returns a pair $(i,i\oplus s)$ and whether its members share a team (3). A frozen language model then phrases the answer (4). (b)~Circuit. Hadamard gates and the diagonal layer $D_x$ write $|\psi_x\rangle$, and $U_s$ rotates the pair basis of mask $s$ onto the computational basis. (c)~For $n=16$, five classical bits can hold the relations among six people (filled dots), and only one queried pair falls inside that set. The quantum memory stores every relation as a phase.}
\label{fig:protocol}
\end{figure*}

\section{Introduction}\label{sec:intro}
Steady advances in classical algorithms and large-scale machine learning are putting pressure on many envisioned quantum advantages: for ground-state problems in chemistry there is as yet no evidence of a generic exponential advantage~\cite{lee2023evaluating}; variational quantum models that provably avoid barren plateaus can often be simulated efficiently on classical computers~\cite{cerezo2025barren}; and several proposed quantum machine-learning speedups have been matched by classical algorithms~\cite{tang2019dequantization}. Rather than pitting quantum computing against artificial intelligence (AI), it is therefore natural to ask what the two can achieve together, and how quantum computing can be integrated with high-performance computing and AI has become one of the most widely discussed questions in the field~\cite{alexeev2025ai}. In this spirit, quantum processors are increasingly used as modules within classical supercomputers: in quantum chemistry, quantum circuits sample electronic configurations and classical supercomputers then diagonalize the Hamiltonian in the subspace they span~\cite{kanno2023qsci,robledo2025chemistry}; in turbulence and weather forecasting, quantum circuits supply high-order statistical priors that are difficult to characterize classically~\cite{wang2026qiml,wang2026memory}. Yet as large language models (LLMs) grow ever more capable, a quantum processor that merely accelerates one numerical step risks having its value absorbed by the growth of classical computing. This raises a more fundamental question: are there problems in AI to which quantum computing can contribute in an essential way, helping AI structurally by resolving a bottleneck that classical methods cannot circumvent on their own?

Long-context memory is one such bottleneck. To sustain long interactions with users, a language model must retain an ever-growing history, and this creates two pressures. The first is memory footprint: the key-value cache of a Transformer grows linearly with context length, reaching roughly 30~GB per $10^5$ tokens for a 70-billion-parameter model~\cite{grattafiori2024llama3}, and dedicated serving systems~\cite{kwon2023vllm} as well as cache compression and eviction schemes~\cite{zhang2023h2o,xiao2024streaming} have been developed to contain this cost. The second is utilization: even when the full context is retained, models struggle to use it reliably. Accuracy drops markedly when the relevant information sits in the middle of the context~\cite{liu2024lost}; the effective context of many models is far shorter than the advertised one~\cite{hsieh2024ruler}; and on tasks that require chaining several facts, widely used models make effective use of only 10--20\% of the context~\cite{kuratov2024babilong}. Fixed-size memories such as state-space models and recurrent memory~\cite{gu2024mamba,bulatov2022rmt,behrouz2025titans} greatly reduce the storage cost, but they must decide what to keep before a query arrives, and both theory and experiment show that any fixed-size classical state must fail on certain recall tasks~\cite{sanford2023representational,jelassi2024repeat,arora2024simple,bhattamishra2024separations}.

Quantum memory can relieve both pressures at once for language models. Writing the history into the relative phases of a quantum state stores only the relations between entities, and each possible query corresponds to a different measurement basis on the same state. Because these bases do not commute, a classical record as small as the quantum register cannot hold the answers to all of them, whereas the quantum state can answer whichever one is asked: interference at readout brings out exactly the relation the query requests. A classical memory must therefore decide at the moment of writing which relations to keep, while a quantum memory lets the query decide. For the relational task studied here, exact answers require at least about $\sqrt{2n}$ classical bits, but only $\log_2 n$ qubits. In what follows we make this concrete on a trapped-ion processor, from text to quantum state to a language-model answer.

\begin{figure*}[t]
\centering
\includegraphics[width=0.95\textwidth]{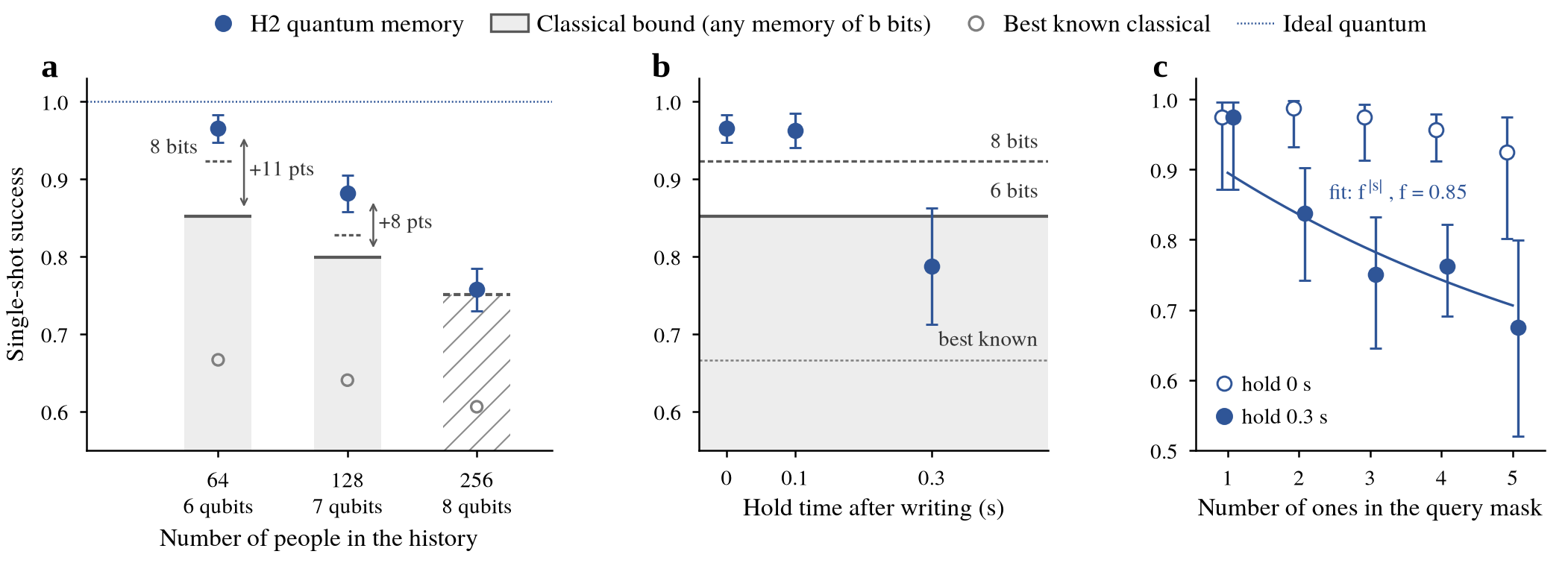}
\caption{Quantum memory on Quantinuum H2-2. (a)~Single-shot success for 64, 128 and 256 people stored in 6, 7 and 8 qubits. Shaded bars show the success reachable by any classical memory with the same number of bits, Eq.~(\ref{eq:bound}), and dashed lines the same bound for eight bits. The hatched bar at $n=256$ assumes the extremal graph. Open circles mark the best classical strategies found. (b)~Success at $n=64$ after a hold time $\tau$, with classical bounds and the best known six-bit strategy. (c)~Success at $n=64$ versus the number $|s|$ of digits marked by the query mask, without hold and after 0.3~s. The curve shows $V_s\propto f^{|s|}$ with $f=0.85$. Error bars are 95\% bootstrap intervals over circuits in (a) and (b) and 95\% Wilson intervals over shots in (c).}
\label{fig:hardware}
\end{figure*}

\section{Task and quantum memory}\label{sec:task}
\subsection{Task and memory}
We study how a language model can answer questions about a long history that it no longer holds in full. A history mentions $n=2^q$ people; person $i$ carries a $q$-bit badge $i$ and belongs to one of two teams, $x_i\in\{0,1\}$. As in long conversations, where a model cannot keep everything it has read, the history is compressed into a memory of fixed size before any question is known, and the text is then discarded. A query then asks about relations between people: a nonzero $q$-bit string $s$, the query mask, pairs each person $i$ with the person whose badge differs from $i$ in the digits marked by $s$, namely $i\oplus s$, and a correct answer names any one such pair and states whether its two members are on the same team. Questions of this kind compare facts that may lie far apart in the text, and because the pairing is revealed only by the query, the memory cannot know in advance which comparisons will be needed. In communication complexity this is a variant of the Hidden Matching problem, one of the clearest cases in which quantum memory is exponentially more economical than classical memory~\cite{baryossef2008exponential,gavinsky2008exponential,buhrman2010nonlocality}.

The quantum memory we use is designed to store such relations compactly and to let the query decide which of them is read. It is the $q$-qubit state
\begin{equation}
|\psi_x\rangle=\frac{1}{\sqrt n}\sum_{i\in\mathbb{F}_2^q}(-1)^{x_i}\,|i\rangle ,
\label{eq:state}
\end{equation}
prepared by Hadamard gates and a diagonal phase layer $D_x$ (Fig.~\ref{fig:protocol}b). Each person is a basis state and the team enters only as a sign; reversing every team changes the state only by a global sign, so the register stores relations between people, not the team of any individual. When the query arrives, at most $q-1$ CNOT gates and one Hadamard gate rotate the pair states $(|i\rangle\pm|i\oplus s\rangle)/\sqrt2$ onto the computational basis. A single measurement then returns a random pair of the matching together with the relative sign of its two amplitudes, which is exactly whether the two people are on the same team. We write the probability of a correct answer as $p=(1+V)/2$, where the visibility $V$ is one for an ideal memory and zero for guessing. Different queries correspond to non-commuting measurements, so each copy of the memory answers one query, whichever is asked, whereas a classical memory must hold answers to all queries at once. This is the memory cost of quantum contextuality~\cite{kleinmann2011memory}, which we now quantify.

\subsection{Hybrid pipeline}\label{sec:pipeline}
The language-model part of the system runs on Wolpertinger, a cluster of graphics processing units (GPUs) within the BEAST testbed of the Leibniz Supercomputing Centre~\cite{chung2025qbeast}, whose nodes each carry one NVIDIA A100 GPU with 80 GB of memory. Each history is a story of 2368 to 10\,392 tokens for $n=64$ to 256. A frozen Qwen2.5-1.5B-Instruct model~\cite{qwen2024qwen25} reads the story one sentence at a time, and a small trained output layer records, for each sentence, which person it mentions and that person's team, without error on 512 held-out stories. These team bits set the phase layer $D_x$ on H2-2, a Quantinuum System Model H2 trapped-ion processor~\cite{moses2023race}. When a question arrives, the measurement outcome is written as one line of text, and a frozen language model turns it into an answer; we use Qwen2.5-7B-Instruct, gpt-oss-20b and DeepSeek-LLM-7B-chat~\cite{qwen2024qwen25,openai2025gptoss,deepseek2024llm}. The system thus extracts facts, stores them in quantum memory and answers from that memory (Fig.~\ref{fig:protocol}a). All language models are used as released, without fine-tuning. They are widely used open-weight decoder-only Transformers from three developers, the architecture of current LLMs~\cite{grattafiori2024llama3}. The extractor reads hidden states and therefore uses open weights, whereas the answering model receives the memory as one line of text, so any instruction-following model can take its place, as the three models in Sec.~\ref{sec:language} show.

\section{Classical limit}\label{sec:classical}
To judge the quantum memory fairly, we compare it with every classical memory of the same size: any procedure that compresses the history into $b$ bits $m$, possibly with shared randomness. The history $x$ is drawn uniformly, and the query mask $s$ uniformly from the nonzero masks, independently of $x$. For a given stored message, the answers to the $N=n-1$ queries pick out one pair of people per query. Drawing each pair as a link gives a graph $G_m$ with $N$ links, and an answer is correct when the sign it announces, $g_{m,s}=\pm1$, matches the teams of the two linked people. Writing the teams as spins $y_i=(-1)^{x_i}$, the number of correct answers is $[N+S_m(y)]/2$, where $S_m=\sum_s g_{m,s}\,y_iy_j$, with $\{i,j\}$ the pair named for $s$, is the energy of an Ising model on $G_m$. A union bound over the $2^b$ messages and a high-temperature expansion, derived in Sec.~\ref{sec:derivation}, give
\begin{equation}
V_{\rm cl}\le\inf_{\lambda>0}\frac{b\ln 2+\Psi_N(\lambda)}{N\lambda},
\label{eq:bound}
\end{equation}
where $\Psi_N(\lambda)=\max_{|E(G)|=N}\ln Z_G(\lambda)$, the maximum taken over all graphs $G$ with $N$ links, and $Z_G(\lambda)=\mathbb{E}_y\exp(\lambda\sum_{\{i,j\}\in G}y_iy_j)$ is the zero-field ferromagnetic Ising partition function on $G$ at inverse temperature $\lambda$. In words, a $b$-bit message lowers the entropy of the history by at most $b\ln2$, and Eq.~(\ref{eq:bound}) limits the correct answers this can buy through the Ising model on $N$ links that orders most easily.

The most easily ordered model can be found exactly (Sec.~\ref{sec:best}): it is a group of about $\sqrt{2n}$ people all linked to one another. Evaluated on this graph with rigorous rounding, Eq.~(\ref{eq:bound}) shows that a classical memory as large as the quantum register answers correctly with probability at most 0.852 at $n=64$ and 0.799 at $n=128$. The best strategies we found by computer search reach only 0.640 at $n=128$, because they spread their links over many people. If every query must be answered correctly, Eq.~(\ref{eq:bound}) requires about $\sqrt{2n}$ bits, which recovers with an explicit constant the $\sqrt n$ law proved for Hidden Matching~\cite{baryossef2008exponential}. This bound is the theoretical limit against which we compare the hardware.

\subsection{Derivation of Eq.~(\ref{eq:bound})}\label{sec:derivation}
Equation~(\ref{eq:bound}) turns the question of how well any $b$-bit memory can do into a question about Ising models, in three steps. First, shared randomness cannot raise the average success above that of the best fixed rule, so the encoder and the reader can be taken as fixed. For each stored message $m$, the number of correct answers is then set by the history through the Ising energy $S_m(y)$ defined above, and the best a memory can do is to store, for each history, the message whose energy is largest. Second, the average of the largest of $2^b$ quantities obeys, for any $\lambda>0$,
\[
\mathbb{E}\max_m S_m\le\frac{1}{\lambda}\Big[b\ln2+\max_m\ln\mathbb{E}\,e^{\lambda S_m}\Big].
\]
The term $b\ln2$ is the cost of choosing among $2^b$ messages, and the second term measures how easily the Ising model on the decoding graph orders. Third, a memory gains nothing from announcing mixed signs: expanding $e^{\lambda S_m}$ in powers of $\tanh\lambda$ leaves only products of signs around closed loops of links, each largest when every sign is positive. What remains is a property of the decoding graph alone, and taking the most favorable graph with $N$ links gives Eq.~(\ref{eq:bound})~\cite{SM}. The same argument holds with $b$ replaced by the information the memory retains about the history, so the bound applies to any classical record that keeps at most $b$ bits about the history, whatever its physical size.

\subsection{The best classical memory}\label{sec:best}
To evaluate Eq.~(\ref{eq:bound}) we must find the decoding graph for which the bound is largest, because a bound computed for any other graph would not hold for every memory. Intuition suggests that the bound is largest for decoding graphs that concentrate their links on a small group of people: the relations within a small group cost few bits to store and can be reused across many queries. We confirm this exactly. A known theorem on graphs~\cite{kelmans1981graphs,csikvari2011applications}, applied to the Ising model~\cite{fortuin1972random}, shows that moving the links of one person onto another never lowers $Z_G$. Applying such moves until nothing changes leaves only graphs of a simple nested form, built by adding people one at a time, each linked either to everyone already present or to no one. These are few enough to check one by one, about $3.7\times10^6$ for $N=127$, so the bound can be computed exactly rather than estimated. In every case we checked, from $N=15$ to 127, the extremal graph is the most concentrated one, a group of about $\sqrt{2n}$ people all linked to one another. This is the classical strategy sketched in Fig.~\ref{fig:protocol}c: the memory commits in advance to a small group and answers through pairs inside it, whereas the quantum memory keeps every pair. Evaluating Eq.~(\ref{eq:bound}) on this graph, with every rounding error pushed upward, gives the bounds quoted above, which therefore hold for every classical memory of the stated size. At $n=256$, where the check was not run, the bound 0.751 holds if the same graph remains extremal.

\subsection{Answering every query}\label{sec:every}
The same picture gives the cost of answering every query correctly. All $N$ links must then carry the right signs. If they lie within a group of $k$ people, which can hold at most $k(k-1)/2$ of them, the memory must record the relative teams of those $k$ people, which takes $k-1$ bits, and spreading the links over more people only raises this number. A classical memory therefore needs about $\sqrt{2n}$ bits: 11 at $n=64$, 16 at $n=128$, 90 at $n=4096$ and 362 at $n=65\,536$, against $\log_2 n$ qubits. Explicit memories built on the strategy of Fig.~\ref{fig:protocol}c come within a factor of $\sqrt2$ of this limit, with 14, 22, 126 and 510 bits. The picture also explains why the best strategies found by computer search stay well below the bound. Memories whose decoding graphs contain no closed loops are limited to $V\le\sqrt{2b\ln2/N}$. At $n=128$ with seven bits, this gives $V\le0.276$, or $p\le0.638$. The best strategy found reaches 0.640, close to this value: its decoding graphs spread their links over about 96 of the 128 people, whereas the extremal graph places them among 17~\cite{SM}.

\begin{figure*}[t]
\centering
\includegraphics[width=0.9\textwidth]{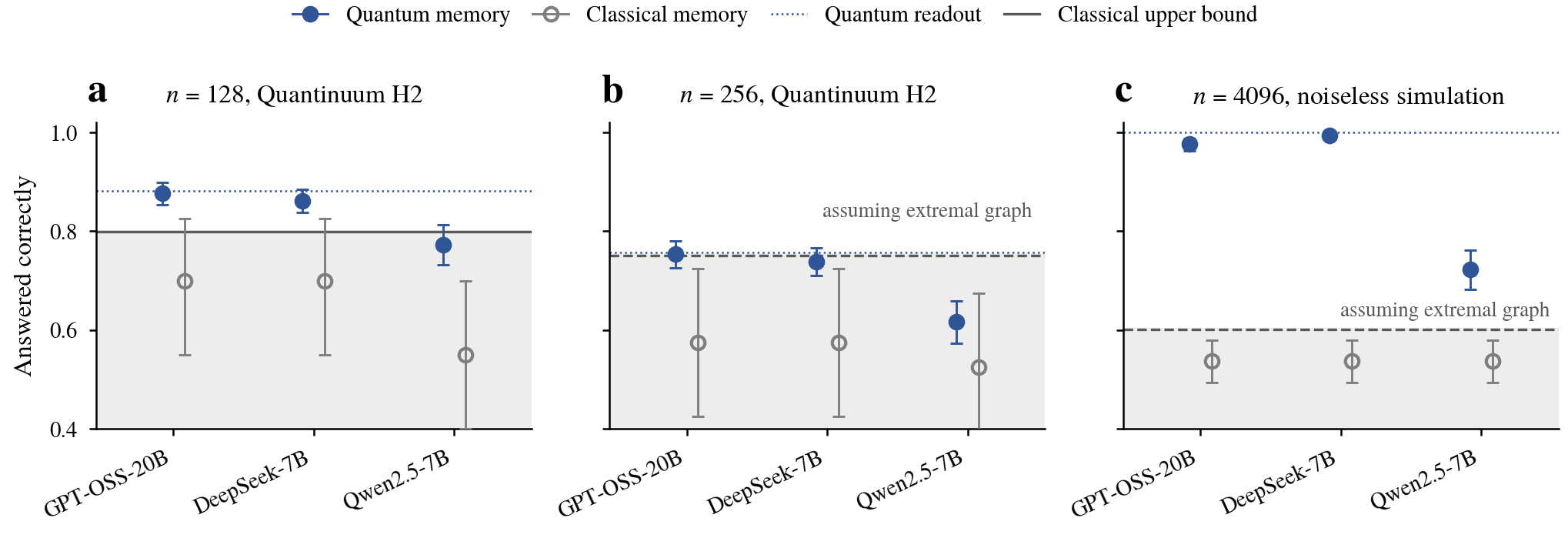}
\caption{Answers of different language models from the same memories. Correct answers of gpt-oss-20b, DeepSeek-LLM-7B-chat and Qwen2.5-7B-Instruct reading the quantum memory (filled circles) and the best classical memory found with the same number of bits (open circles), at (a)~$n=128$ and (b)~$n=256$ on H2-2 and (c)~$n=4096$ in noiseless simulation. The shaded region lies below the bound of Eq.~(\ref{eq:bound}) for any classical memory of the same size, read by any language model; dashed lines assume the extremal graph. Dotted lines show the success of the quantum readout itself. Error bars are 95\% bootstrap intervals over circuits in (a) and (b) and over stories in (c).}
\label{fig:models}
\end{figure*}

\begin{figure*}[t]
\centering
\includegraphics[width=\textwidth]{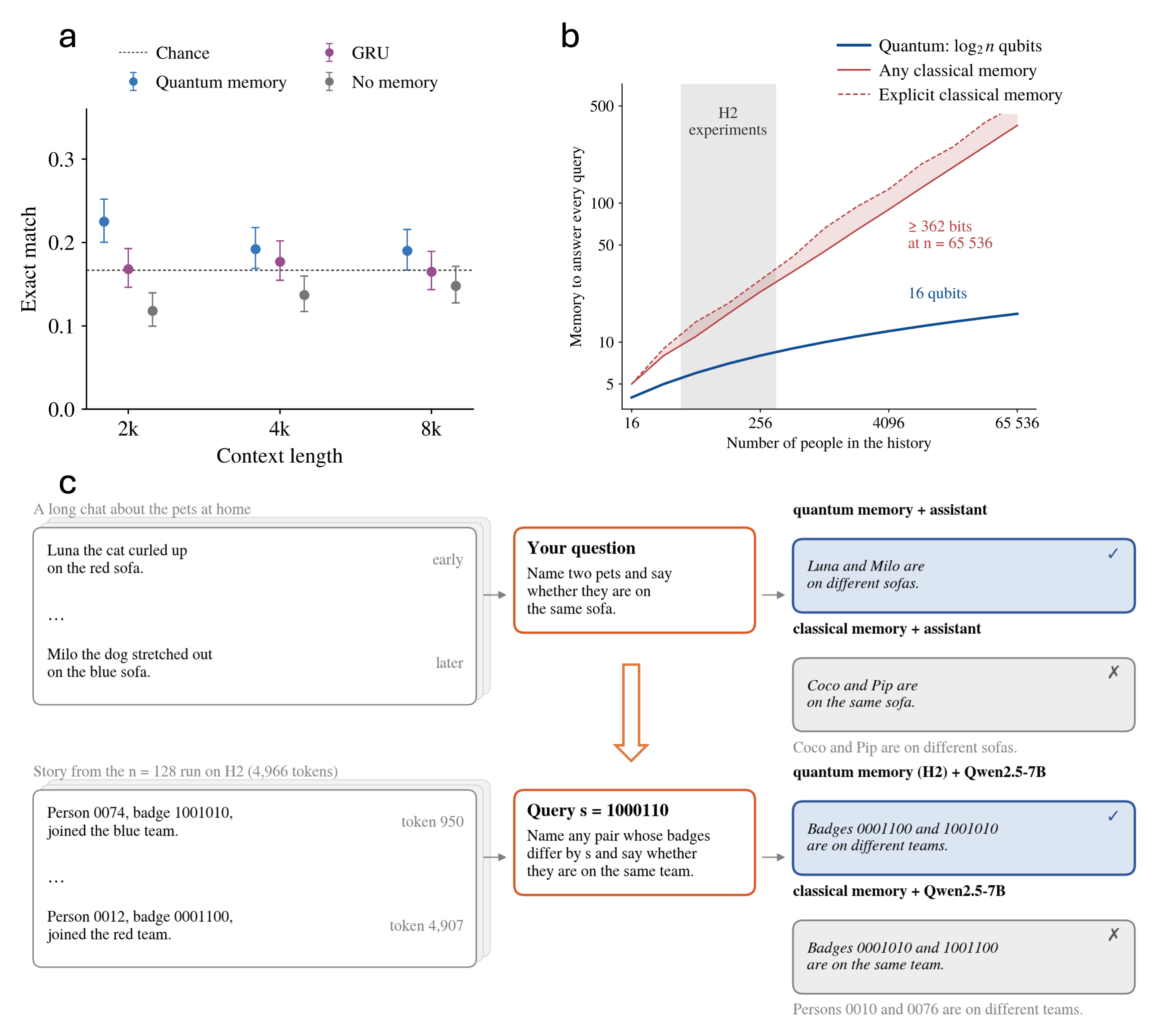}
\caption{The memory in use. (a)~Exact match on the official BABILong qa2 split (999 stories) for a learned 12-qubit memory in noiseless simulation, a GRU memory and no memory. The dotted line marks chance. Error bars are 95\% Wilson intervals over the 999 stories. (b)~Memory needed to answer every query exactly: $\log_2 n$ qubits, compared with the lower bound for any classical memory from Eq.~(\ref{eq:bound}) and with explicit classical constructions. The gray band marks the sizes run on H2-2. (c)~The upper row illustrates the task with an everyday example. The lower row shows an example from the $n=128$ run on H2-2: the two stored facts with their positions in the story, the query, and the answers of Qwen2.5-7B reading the quantum memory and the best seven-bit classical memory found. Gray text gives the true relation of the pair named through the classical memory.}
\label{fig:scaling}
\end{figure*}

\section{Hardware}\label{sec:hardware}
All hardware experiments were run on the Quantinuum H2-2 trapped-ion processor (protocol in Sec.~\ref{sec:protocol}). For histories of 64 and 128 people, the quantum memory answers a query correctly in a single shot with probability 0.965 and 0.882, against at most 0.852 and 0.799 for any classical memory of the same size, with the lower ends of the 95\% intervals also above these bounds (Fig.~\ref{fig:hardware}a). At these two sizes the quantum memory therefore outperforms every classical encoding of the history of the same size. At $n=256$ the memory exceeds the best classical strategy we found by 15 points and lies at the level of the bound.

The size at which this benefit holds is set by the noise per gate. Modeled as depolarization of the register after each two-qubit gate, the effective loss per gate, $\epsilon$, rises from 0.12\% at $n=64$ to 0.26\% at $n=256$, above the native two-qubit error of 0.083\% reported for H2-2 at the time of the runs~\cite{SM}, most likely from idling and ion transport during the longer writes. Since the classical bound decreases as $q/\sqrt n$ and the quantum visibility as $e^{-\epsilon n}$, the benefit holds up to a size that grows as $1/\epsilon$. At $n=256$ it holds for $\epsilon<0.27\%$, close to the measured value, which is why this point lies at the bound.

\subsection{Storage}\label{sec:storage}
We designed the memory so that the stored relations are carried by multi-qubit coherence, and the measured decay confirms this. Holding the written state for 0.1~s at $n=64$ before the query leaves the probability of a correct answer unchanged and above the classical bound, and after 0.3~s it is 0.788, still above the best known classical strategy (Fig.~\ref{fig:hardware}b). A phase flip on qubit $k$ reverses the relative sign of $|i\rangle$ and $|i\oplus s\rangle$ only if $s_k=1$, so the answer to query $s$ is carried by a correlation among the $|s|$ qubits marked by $s$, and dephasing reduces its visibility as $V_s(\tau)=V_s(0)\,f(\tau)^{|s|}$, where $f(\tau)$ is the coherence left on each qubit after the hold~\cite{SM}\nocite{holevo1973bounds,donsker1975asymptotic,griffiths1967correlations,bullock2004asymptotically,yoder2025tour}. The data follow this dependence (Fig.~\ref{fig:hardware}c): without hold the probability of a correct answer is nearly the same for all queries, whereas after 0.3~s it decreases with $|s|$ as $f^{|s|}$ with $f=0.85$. Bit-flip errors, which relabel people, would affect all queries alike, so the dependence on $|s|$ identifies dephasing of multi-qubit coherence as what erases the stored relations.

\subsection{Hardware protocol}\label{sec:protocol}
For $n=128$ and 256, forty circuits were generated from the extractor's output on held-out stories, with stories and query masks drawn under a seed fixed before submission, and each circuit was run for 40 shots; the $n=64$ run of ten circuits used ground-truth labels, which coincide with the extractor's output. To compare with the classical bound, which concerns a single answer, each shot is scored as an independent answer, without majority voting. The single-shot success probabilities are $0.965\,[0.948,0.983]$, $0.882\,[0.858,0.904]$ and $0.758\,[0.730,0.784]$, with 95\% bootstrap intervals over circuits. The hold was a sleep instruction on every qubit after writing; at $n=64$ it gives $0.963\,[0.940,0.985]$ after 0.1~s and $0.788\,[0.713,0.863]$ after 0.3~s.

\section{From measurement to language}\label{sec:language}
A language model can turn the measured relation directly into an answer, and this holds across models. Three frozen models from different developers read the same hardware outcomes, and each is compared with the best classical memory found with the same number of bits, read by the same model (Fig.~\ref{fig:models}). At $n=128$, gpt-oss-20b and DeepSeek-LLM-7B-chat answer correctly in 87.8\% and 86.1\% of cases, above the bound of 0.799 for any classical memory of the same size. This bound holds for the whole pipeline, because a classical memory read by any language model is still a classical memory of the same size. Qwen2.5-7B-Instruct answers correctly in 77.3\% of cases, and every model answers correctly more often from the quantum memory than from the classical one, here as at $n=4096$ (Fig.~\ref{fig:models}c), with the 95\% interval of the difference above zero for each model~\cite{SM}. Figure~\ref{fig:scaling}c shows one answer of Qwen2.5-7B-Instruct next to the answer obtained from the classical memory.

\subsection{Scaling}\label{sec:scaling}
For longer histories the separation grows further. To answer every query exactly, the classical requirement grows exponentially with the number of qubits: 12 qubits correspond to at least 90 classical bits and 16 qubits to at least 362 (Fig.~\ref{fig:scaling}b). In noiseless simulation, a context of 106\,496 tokens about 4096 people is stored in 12 qubits; the ideal readout answers all 512 test queries, the best 12-bit classical strategy we found answers 53.7\%, close to chance, and the language models answer correctly from the quantum readout in up to 99.4\% of cases (Fig.~\ref{fig:models}c).

\subsection{Standard benchmark}\label{sec:babilong}
A quantum memory can also help a frozen language model on a standard task outside the theory. On the official BABILong qa2 split~\cite{kuratov2024babilong}, a learned 12-qubit memory read with 64 shots per story raises the exact-match accuracy of a frozen Qwen2.5-1.5B-Instruct model at 2k tokens from 16.8\% with a GRU memory~\cite{cho2014learning} to 22.5\% (Fig.~\ref{fig:scaling}a).

The learned memory writes the story into 12 qubits chunk by chunk, and its measurement statistics enter the frozen language model as soft prompts; it was simulated without noise, with 64 shots per story~\cite{SM}. Each answer is one of six locations, so guessing gives 1/6. On the 999 official BABILong qa2 stories, split into chunks of 256 tokens, the quantum memory answers 225, 192 and 190 correctly at 2k, 4k and 8k tokens, against 168, 177 and 165 for the GRU memory and 118, 137 and 148 without memory. McNemar tests against the GRU give $p=9.2\times10^{-4}$, 0.41 and 0.15.

\begin{figure*}[htbp!]
\centering
\includegraphics[width=\textwidth]{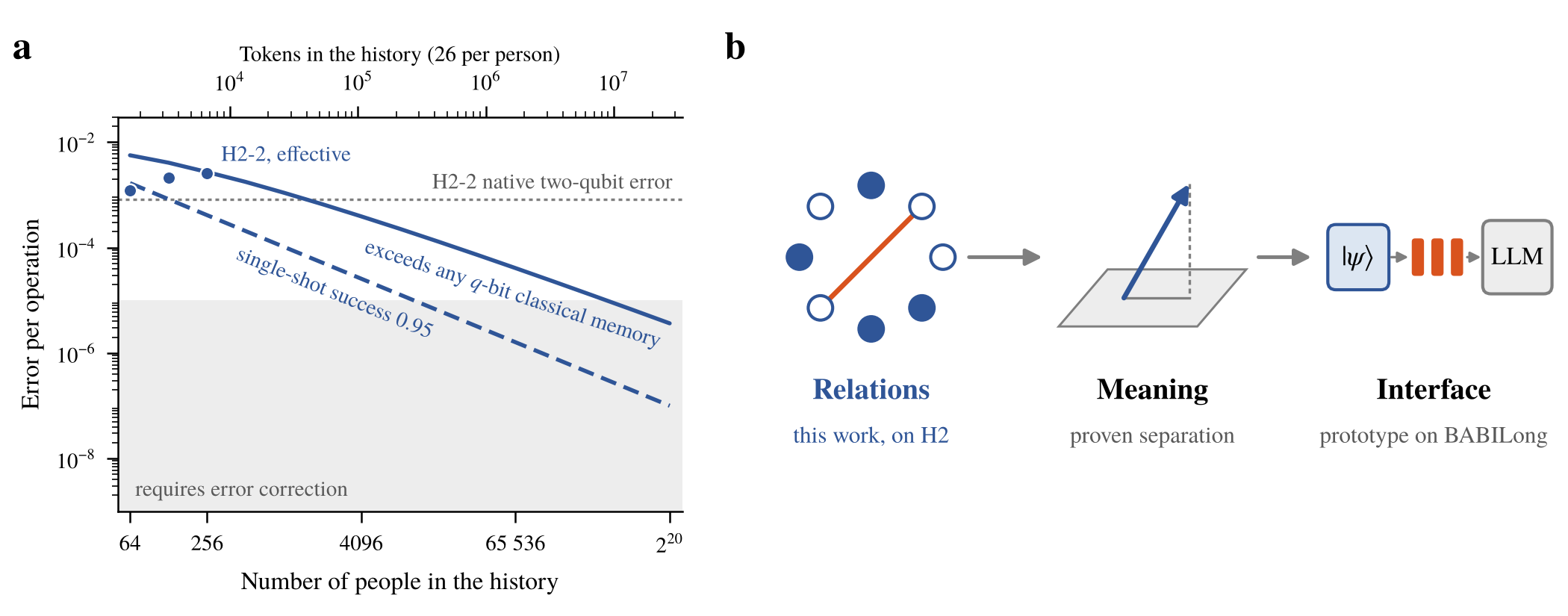}
\caption{Outlook. (a)~Error per operation that a memory for $n$ people can tolerate. Operations are the two-qubit gates of the write layer, or its Toffoli gates after error correction. Below the solid line, the memory still exceeds the bound of Eq.~(\ref{eq:bound}) for $q$ bits (beyond $n=128$ assuming the extremal graph). Below the dashed line, its single-shot success stays above 0.95. Points show the effective loss per two-qubit gate on H2-2, and the dotted line its native two-qubit error. (b)~From relational to semantic memory. Filled and open points mark the two teams, and the orange line joins the queried pair. The arrow is a stored text embedding and the plane a query subspace. Orange bars are soft prompts passed to the language model.}
\label{fig:outlook}
\end{figure*}

\section{Discussion}\label{sec:discussion}
For deferred relational queries, a quantum register addresses both pressures on long-context models described at the outset. First, it is small: its size grows as $\log_2 n$, while any classical memory that answers every such query needs about $\sqrt{2n}$ bits or more. Second, it keeps every relation available: nothing has to be discarded when the history is written, and the question decides which relation is read. In a deployed system the register would sit beside the language model, as compressed key-value caches do today~\cite{zhang2023h2o,xiao2024streaming}: the model itself is unchanged, and the memory is written once and read when a question arrives.

The benefit comes from three features of the queries: they ask about relations between facts, arrive after the history is written, and call for non-commuting readouts. Long conversations have all three: a user can ask at any point how two earlier facts relate, and the model cannot know in advance which pair will matter. A quantum register therefore complements the classical memory of a language model: lookup of single values remains classical, where random-access-code bounds leave no scalable quantum advantage~\cite{nayak1999optimal}, and relations whose relevance is set only by the question are kept in the register.

Earlier experiments on such separations stopped short of any application. With photons, Hidden Matching surpassed the best known classical protocol, but beating the proven bound would have required about $10^6$ people~\cite{kumar2019experimental}. On trapped ions, a memory separation was shown for random quantum states that carry no data~\cite{kretschmer2025demonstrating}, and Hidden Matching was run in the streaming model with its space advantage projected to fault-tolerant hardware~\cite{niroula2025streaming}. This work places the separation inside a working language pipeline: facts are extracted from long stories, stored as phases and read back by a language model to answer questions. An explicit bound, tight at the sizes run today, certifies that no classical memory of the same size could match it.

\section{Outlook}\label{sec:outlook}
The size up to which the present memory outperforms classical memories is set by the product of gate error and history length (Sec.~\ref{sec:hardware}). Error correction replaces the gate error in this product by the logical error rate (Fig.~\ref{fig:outlook}a), and the write layer has a simple fault-tolerant form: $D_x$ is a phase oracle for the team bits, which table lookup implements with about $n$ Toffoli gates and $q$ ancilla qubits~\cite{babbush2018encoding}. A history of $2^{16}$ people, 1.7 to 2.9 million tokens in stories like ours, would then occupy 16 logical qubits and 16 ancillas and take about $6.6\times10^4$ Toffoli gates per copy; $2^{20}$ people, 27 to 46 million tokens, would take 20 logical qubits, 20 ancillas and about $10^6$ Toffoli gates. A logical error per Toffoli gate below about $10^{-6}$ and $10^{-7}$, respectively, gives a single-shot success above 0.95. These estimates and the conditions for using such a memory are given in the Supplemental Material~\cite{SM}.

Error correction extends the length of the histories; developing the encoder, the query protocol and the model interface together extends the kinds of questions the memory can answer (Fig.~\ref{fig:outlook}b). The same register can hold richer relations, such as several attributes per person, and streaming versions of relational problems already run on trapped ions~\cite{niroula2025streaming}. Other query families, such as checking a list of claims against a compressed context~\cite{gavinsky2008exponential}, would extend the approach to consistency checks of generated text. Meaning can also enter the state directly. If the amplitudes encode a normalized embedding of a passage and a query asks whether it lies in a given subspace or in its orthogonal complement, as in the vector-in-subspace problem, a quantum memory needs $O(\log n)$ qubits while any classical memory needs at least of order $n^{1/3}$ bits~\cite{raz1999exponential,klartag2011quantum}. This points to quantum memories of learned text embeddings. On the model side, the outcome can reach the language model through learned soft prompts instead of a line of text, as the learned memory on BABILong already does (Sec.~\ref{sec:babilong}).

For LLMs, these results matter most for memory. Today the memory of an LLM sits on GPUs: its key-value cache grows linearly with the conversation and limits how many conversations a server can hold~\cite{kwon2023vllm}, and the electricity used by data centers is projected to more than double by 2030, driven mainly by AI~\cite{iea2025energy}. For relational queries posed after writing, a quantum register grows only as $\log_2 n$, whereas a classical memory that answers every such query needs about $\sqrt{2n}$ bits, and current hardware already realizes this for histories of 128 people. Once fault-tolerant processors reach a few dozen logical qubits with logical errors of $10^{-6}$ to $10^{-7}$ per gate, a quantum processing unit (QPU) beside the GPUs could hold the relations in a conversation of millions of tokens and return them with single-shot success above 0.95, while the gap to classical memory widens as the conversation grows. The GPUs would then read and write language while the QPU keeps the relations, freeing the LLM from the memory limit that now caps how much of a long conversation it can use.

\begin{acknowledgments}
The authors thank Quantinuum for facilitating access to the Quantinuum System Model H2 quantum processors via Quantinuum Nexus and for providing additional technical assistance. We also thank the staff of the Leibniz Supercomputing Centre for operational support, and NVIDIA for assistance with GPU software stacks. Part of the performance results have been obtained on systems in the test environment BEAST (Bavarian Energy Architecture \& Software Testbed) at the Leibniz Supercomputing Centre. P.V.C. acknowledges funding support from the European Commission CompBioMed Centre of Excellence (Grant Nos. 675451 and 823712) and from the UK Engineering and Physical Sciences Research Council through UKCOMES (EP/R029598/1) and SEAVEA (EP/W007711/1). P.V.C. also acknowledges support from DOE INCITE awards (2025--2026) for computational resources at the Oak Ridge and Argonne Leadership Computing Facilities under the COMPBIO3 project.
\end{acknowledgments}

\section*{Data Availability}
The data that support the findings of this article are available from the authors upon reasonable request.

\section*{AI Use Disclosure}
Claude Opus 5.5 (Anthropic) was used to check, edit and revise the text of the manuscript and the Supplemental Material. Grok 4.7 (xAI) assisted in writing the code for the language-model components. The authors directed both uses, reviewed every change and checked the code and its results, and take full responsibility for the content.

\bibliography{qellm}

\end{document}